\documentclass[aps,pra,reprint,amsmath,amssymb,longbibliography,superscriptaddress,floatfix]{revtex4-2}
\usepackage{amsthm,bm,mathtools}
\usepackage{graphicx,xcolor}
\usepackage{microtype,needspace}
\usepackage[colorlinks=true,linkcolor=blue!45!black,citecolor=blue!45!black,urlcolor=blue!45!black]{hyperref}
\hypersetup{pdftitle={Optimal Error Trade-offs for Jointly Measuring Sharp Binary Observables},
            pdfauthor={Jin Cai and Sixia Yu}}
\newtheorem{theorem}{Theorem}
\begin{document}
\title{Optimal Error Trade-offs for Jointly Measuring Sharp Binary Observables}
\author{Jin Cai}
\affiliation{Department of Modern Physics and National Laboratory for Physical Sciences at Microscale,
University of Science and Technology of China, Hefei, Anhui 230026, China}

\author{Sixia Yu}
\email[Contact author: ]{yusixia@ustc.edu.cn}
\affiliation{Department of Modern Physics and National Laboratory for Physical Sciences at Microscale,
University of Science and Technology of China, Hefei, Anhui 230026, China}
\affiliation{Hefei National Laboratory,
University of Science and Technology of China,
Hefei 230088, China}
\date{\today}
\begin{abstract}
We study the joint measurement of  sharp binary observables
in finite dimensions in two settings, a general incompatible pair and a pairwise anticommuting set, with
errors quantified by the squared
statistical distance between target and marginal distributions. We characterize the optimal error trade-offs by their Pareto boundaries and compare  individual errors and weighted errors evaluated jointly on a common state. 
For any incompatible pair, the common-state Pareto boundary is a line segment obtained from optimal joint measurements on the individual-error Pareto boundary.
For pairwise anticommuting targets, the marginals minimizing the worst-case weighted loss are unique. In both classes, every joint measurement minimizing that loss covers the minimum-loss slice using pure input states. A common-state Pareto point can be attained by a joint measurement whose individual worst-case error vector is Pareto optimal if and only if the point lies on this slice. For anticommuting targets, the slice exhausts the boundary if and only if the minimum loss \(t\) does not exceed the smallest weight. When \(t\) exceeds the smallest weight, near every slice point there are Pareto points that reduce each of its positive errors while assigning any prescribed sufficiently small positive error to a chosen marginal whose weight is below \(t\).
Finally, two anticommuting triples in dimension four have identical individual error regions, minimum losses, and slices for every positive weight vector. Yet, for some weights, only one admits a Pareto point on the third error axis.

\end{abstract}
\maketitle

\section{Introduction}\label{sec:introduction}
Incompatible observables cannot be measured in a single experimental apparatus.
Measurement incompatibility is a valuable resource in quantum
information~\cite{guhne2023,buscemi2020}, closely related to quantum
nonlocality~\cite{wolf2009} and steering~\cite{quintino2014}, and
offers advantages in suitably chosen state discrimination tasks
involving multiple ensembles~\cite{skrzypczyk2019}. A single joint
measurement can nevertheless approximate the target observables
through its marginals. There are two natural ways to evaluate
the resulting errors in the worst case.

Individual errors are obtained by maximizing each marginal error
separately over input states. These maxima need not be attained
on the same state. Individual error regions have been studied
using transport costs
for finite nondegenerate observables~\cite{schwonnek2016}.
For sharp qubit pairs, tight sum bounds are known for operator-norm
distances between corresponding effects~\cite{buschheinosaari2008}
and squared Wasserstein distances of order two~\cite{blw2014}.
For outcomes $\pm1$, the effect distance is half the maximum
statistical distance. The squared Wasserstein distance is twice
the statistical distance on each state, since transporting
probability between the two labels costs four per unit mass.
Yu and Oh derived the full tradeoff for statistical distance
and constructed optimal joint measurements~\cite{yuoh2014}.
Xiong \emph{et al.} tested it with a trapped ion~\cite{xiong2017}.
Bullock and Busch compared maximization over all states with
calibration on target eigenstates~\cite{bullock2018}.

Reardon-Smith determined the individual error region for an
orthogonal Pauli triple using unsquared distances~\cite{reardon2019}.
For Pauli strings, McNulty \emph{et al.} gave a necessary and
sufficient condition for a joint measurement to meet prescribed
bounds on the individual worst-case total variation
distances~\cite{mcnulty2026}. Eriksson minimized the largest
operator-norm distance between corresponding effects for pairs
of projections with a common visibility and for anticommuting
families with possibly different visibilities~\cite{eriksson2026}.

Common-state errors are evaluated by maximizing the sum of the
marginal errors over a single input state.
For a pair of qubit observables, Ma \emph{et al.} maximized
a loss that, in our convention, equals twice the sum of the
two statistical distances~\cite{ma2016}. For qubit triples,
Qin \emph{et al.}~\cite{qin2019} and Qin and Fei~\cite{qin2022}
studied the analogous sum for unbiased marginals. Yu \emph{et al.}
allowed biased marginals~\cite{yu2023}, and Mao \emph{et al.}
tested a related bound with a single photon~\cite{mao2023}.
These losses are linear in the absolute probability deviations.
For discrete observables, Barchielli, Gregoratti, and Toigo
evaluated the sum of relative entropies on a common input state
and minimized its worst-case value over joint measurements~\cite{bgt2018}.

We study sharp binary observables in finite dimension and
quantify each marginal error by the squared statistical distance
between the marginal and target outcome distributions. Both
distributions can be measured on separate ensembles prepared
in the same state. We compare two worst-case evaluations of
this error. \emph{Individual evaluation} maximizes each marginal
error separately over input states. For \emph{common-state evaluation},
we define the \emph{loss} on a given input state as a sum of the
marginal errors with fixed positive weights. We maximize this
loss over input states and retain the complete error vector of
every maximizing state. These vectors show how the same worst-case
loss can be distributed differently among the marginals.

Squaring each statistical distance preserves the ordering of
individual errors but can change which states maximize their
weighted sum. As the compatible marginals vary, including biased
ones, the two evaluations give the individual and common-state
error regions (Sec.~\ref{sec:framework}). On the global strong
lower Pareto boundary of either region, reducing any error
requires increasing another. Does minimizing the worst-case weighted
loss suffice to recover the entire common-state Pareto boundary?
Can a single optimal joint measurement realize this boundary
by varying only the maximizing input state?

For incompatible pairs the individual boundary determines a
common-state Pareto segment (Sec.~\ref{fd:section}). For pairwise
anticommuting targets we identify exactly when the points of
minimum worst-case loss exhaust the common-state boundary
(Sec.~\ref{anti:section}). Otherwise, measurements with larger
loss give additional Pareto points near every minimum-loss
point. Two triples in dimension four show that the full
common-state boundaries can differ even when the individual
regions and all minimum losses and slices agree.

\section{Two worst-case evaluations}\label{sec:framework}
Let $A_1,\ldots,A_m$ be sharp binary targets on a complex Hilbert
space $\mathcal H$ of finite dimension $d$. We take $m\geq2$,
$A_j=A_j^\dagger$, and $A_j^2=I$. The effects for outcomes
$\pm1$ are $(I\pm A_j)/2$. We assume pairwise incompatibility,
equivalently $[A_i,A_j]\ne0$ for $i\ne j$~\cite{heinosaari2008}.
This assumption concerns the full space.

\emph{Compatible approximations.}
Identify a binary measurement with the difference $N_j$ of
its effects, so that $-I\leq N_j\leq I$. A tuple $N=(N_j)_j$
is a \emph{compatible approximation} if stochastic readouts of
a single parent measurement give the effects $(I\pm N_j)/2$. Sampling the readouts independently
conditional on the parent outcome gives a \emph{joint measurement},
a positive operator-valued measure (POVM) $G$ on sign vectors
$\nu\in\{-1,1\}^m$ with
\begin{equation}\label{eq:parent-definition}
 G_\nu\geq0,\qquad \sum_\nu G_\nu=I,\qquad N_j=\sum_\nu\Gamma_{\nu|j}G_\nu .
\end{equation}
Conversely, $G$ is a parent with deterministic coordinate readouts.
Throughout, $N$ ranges over all compatible marginal tuples, including
biased ones. Different joint measurements can have the same $N$.

\emph{Marginal error.}
On a state $\rho$, the probabilities for the two outcomes differ
between marginal and target by $\pm\operatorname{Tr}(\rho H_j)/2$,
where $H_j=N_j-A_j$. We use the statistical distance
$\sum_{s=\pm1}|p_s-p'_s|$ between distributions $p,p'$.
For binary outcomes this distance is the absolute difference
of the means. Its square gives the same marginal error in both
evaluations,
\begin{equation}\label{eq:loss}
 q^N(\rho)=\bigl(q_j^N(\rho)\bigr)_{j=1}^m,\qquad
 q_j^N(\rho)=[\operatorname{Tr}(\rho H_j)]^2 .
\end{equation}
Thus each error lies in $[0,4]$ and depends on $G$ only through
its marginals.

\emph{Individual evaluation.}
Maximizing separately gives the \emph{individual worst-case errors}
\begin{equation}\label{eq:individual}
 Q_j^{\rm ind}(N)=\max_\rho q_j^N(\rho)=\|H_j\|^2 ,
\end{equation}
where $\|\cdot\|$ is the operator norm. An eigenstate of $H_j$
with eigenvalue of largest modulus attains the maximum.
The resulting vectors form the \emph{individual error region}
\[
 \mathcal A=\{Q^{\rm ind}(N):N\text{ compatible}\}.
\]

\emph{Common-state evaluation.}
Fix weights $\alpha_j>0$. Maximizing the \emph{weighted loss}
$\alpha\cdot q^N(\rho)$ gives the \emph{worst-case common loss}
and the set of \emph{maximizing states},
\[
 W_\alpha(N)=\max_\rho\alpha\cdot q^N(\rho),\quad
 M_\alpha(N)=\underset{\rho}{\operatorname{argmax}}\,\alpha\cdot q^N(\rho).
\]
We retain the full error vector of every maximizing state.
Varying $N$ gives the \emph{common-state error region}
\begin{equation}\label{eq:common-region}
 \mathcal C_\alpha=\bigcup_{N\text{ compatible}}
 \{q^N(\rho):\rho\in M_\alpha(N)\}.
\end{equation}
Since $W_{c\alpha}=cW_\alpha$ and $M_{c\alpha}=M_\alpha$ for
$c>0$, only weight ratios matter for $\mathcal C_\alpha$.

Each vector in \eqref{eq:common-region} has a pure realizing state
for the same $N$. Decompose a maximizing state into pure states.
The loss is a strictly convex function of the residual means
$(\operatorname{Tr}(\rho H_j))_j$. Its value at their average is
$W_\alpha(N)$, while each component state gives at most this value.
Equality in the convexity bound forces all components of positive
probability to have the same residual means and hence the same errors.

Testing an individual maximizer for each $j$ and bounding each
error by its own maximum give
\begin{equation}\label{eq:fixed-device-bounds}
 \max_j\alpha_j Q_j^{\rm ind}(N)\leq W_\alpha(N)
 \leq\alpha\cdot Q^{\rm ind}(N).
\end{equation}
Since all weights are positive, equality on the right holds exactly
when one state attains all individual worst-case errors.

\emph{Pareto optimality and realization.}
For $\mathcal R\subseteq\mathbb R^m$, let $x'$ dominate $x$ if
$x'\leq x$ coordinatewise and $x'\ne x$. The global strong lower
Pareto boundary consists of all undominated points,
\begin{equation}\label{eq:pareto}
 \operatorname{Min}\mathcal R
 =\{x\in\mathcal R:\nexists\,x'\in\mathcal R,\ x'\leq x,\ x'\ne x\}.
\end{equation}
We compare with the entire region, including its points with
zero coordinates. We call $N$ \emph{individually Pareto optimal}
if $Q^{\rm ind}(N)\in\operatorname{Min}\mathcal A$.

A tuple $N$ \emph{realizes} $x\in\mathcal A$ if $Q^{\rm ind}(N)=x$.
It \emph{realizes} $y\in\mathcal C_\alpha$ if $q^N(\rho)=y$ for
some $\rho\in M_\alpha(N)$. These terms apply also to any $G$
with marginals $N$. Pointwise realization allows $G$ to vary
with the point. A single joint measurement \emph{covers} a set
in $\mathcal C_\alpha$ if it realizes every point by varying only
the maximizing state, with all readouts fixed.

Both regions are compact. Joint measurements and states range
over compact sets, and the maximizing condition is closed by
continuity of the loss for every competing state. For either
region $\mathcal R$ and any $y\in\mathcal R$, minimizing
$\sum_j x_j$ over $\{x\in\mathcal R:x\leq y\}$ gives a point
of $\operatorname{Min}\mathcal R$ below or equal to $y$.

Within $[0,4]^m$, every vector above a point of $\mathcal A$
also belongs to $\mathcal A$. To see this, independently replace the
$j$th report by $+1$ with probability $\lambda_j$. This changes
$N_j$ to $(1-\lambda_j)N_j+\lambda_j I$ and preserves compatibility.
As $\lambda_j$ runs from zero to one, the individual error varies
continuously from its original value to $\|I-A_j\|^2=4$, since
incompatibility excludes $A_j=\pm I$. The intermediate value theorem gives
each prescribed increase independently.

\emph{Scalar optimality and the minimum-loss slice.}
Define the \emph{minimum worst-case common loss}
\begin{equation}\label{eq:scalar-optimum}
 t(\alpha)=\min_N W_\alpha(N)
          =\min_N\max_\rho\sum_{j=1}^m\alpha_j q_j^N(\rho).
\end{equation}
Compactness gives attainment. Write $t=t(\alpha)$ for fixed weights.
We call $N$ and any $G$ with these marginals \emph{scalar optimal}
if $W_\alpha(N)=t$. For $c>0$, $t(c\alpha)=ct(\alpha)$ with the
same minimizers.

By \eqref{eq:fixed-device-bounds}, minimizing the largest weighted
individual worst-case error gives a lower bound,
\begin{equation}\label{eq:individual-bound}
 s_*=\min_{x\in\mathcal A}\max_j\alpha_j x_j
    =\min_{x\in\operatorname{Min}\mathcal A}\max_j\alpha_j x_j\leq t .
\end{equation}
The minima agree because every individual vector bounds a Pareto
point from above. Incompatibility gives $0\notin\mathcal A$, so
$s_*>0$. In both classes below $s_*=t$. Then every scalar-optimal
tuple attains $s_*$, but the converse requires additional conditions.

Every $y\in\mathcal C_\alpha$ realized by $N$ satisfies
\begin{equation}\label{eq:supporting-bound}
 \alpha\cdot y=W_\alpha(N)\geq t .
\end{equation}
The supporting hyperplane $\alpha\cdot y=t$ has axis intercepts
$Q_j=t/\alpha_j$. Write $Q=(Q_j)_j$ for the \emph{intercept vector}.
Its entries need not equal the individual errors $Q_j^{\rm ind}(N)$
of a scalar-optimal tuple. The nonnegative part of the hyperplane
is the \emph{intercept simplex}. Its attainable points form the
\emph{minimum-loss slice}
\begin{equation}\label{eq:minimum-loss-slice}
 D_\alpha=\{y\in\mathcal C_\alpha:\alpha\cdot y=t\}.
\end{equation}
Every slice point is Pareto optimal because domination strictly
lowers the loss. The full Pareto boundary can also contain points
with larger loss. Both $Q$ and $D_\alpha$ are unchanged by a
common positive rescaling of the weights.

For fixed $\alpha$ and $x\in\mathcal A$, the sets of tuples
realizing $x$ and attaining $t$ are, respectively,
\begin{equation}\label{eq:realizing-approximations}
 \begin{aligned}
 \mathfrak I_x&=\{N:Q^{\rm ind}(N)=x\},\\
 \mathfrak L_\alpha&=\{N:W_\alpha(N)=t\}.
 \end{aligned}
\end{equation}

\section{Incompatible sharp binary pairs}\label{fd:section}
\subsection{Pareto boundaries from a critical plane}\label{fd:attainment}

For a pair, any reducing plane on which the commutator attains
its norm determines both Pareto boundaries.
We first give the reduction and the qubit construction. We then
prove the bounds and characterize equality for arbitrary joint
measurements, including those that couple different subspaces.

\emph{Reduction to qubit pairs.}
To decompose the two projections $(I+A_j)/2$ into common reducing
blocks~\cite{halmos1969,hkr2014}, set
\begin{equation}\label{fd:geometry}
\begin{gathered}
 C=(A_1A_2+A_2A_1)/2,\quad S=(I-C^2)^{1/2},\\
 \Delta_*=\|S\|=\tfrac12\|[A_1,A_2]\|>0 .
\end{gathered}
\end{equation}
The operator $C$ commutes with both targets, and
$I-C^2=-[A_1,A_2]^2/4\geq0$. On the $g$-eigenspace of $C$,
$(A_2-gA_1)^2=(1-g^2)I$. For $|g|=1$ this gives $A_2=gA_1$,
so $\ker S$ decomposes into common eigenlines. For $|g|<1$,
put $\delta=\sqrt{1-g^2}$. The Hermitian involution
$(A_2-gA_1)/\delta$ anticommutes with $A_1$ and interchanges
its two eigenspaces within this block. Pair each vector of an
orthonormal basis of the $+1$ eigenspace with its image. Each
pair spans a reducing plane $K$ on which
\[
 A_1|_K=Z,\quad A_2|_K=gZ+\delta X,\quad S|_K=\delta I_K ,
\]
where $Z,X$ are Pauli matrices. Write $\delta_K=\delta$ on this
plane. We call $K$ \emph{critical} if $\delta_K=\Delta_*$.
At least one such plane exists since $\Delta_*>0$.

\emph{Qubit tradeoff.}
Write $E_j=\|H_j\|=\sqrt{Q_j^{\rm ind}(N)}$ for the unsquared
individual worst-case errors. Denote the individual error region
of the restricted pair by $\mathcal A_\delta$. Reversing the
second target and its reported sign together changes $g$ to $-g$
and preserves all errors. Thus $\delta$ suffices to specify the
region. For $0\leq\theta\leq\pi/2$ put
\[
 r=\cos\theta,\qquad p=\sin\theta,\qquad \kappa_\delta=\sqrt{1+2\delta rp}.
\]
The support weights $r,p$ act on the unsquared errors $E_1,E_2$,
whereas $\alpha_j$ weight the squared errors on a common state.
In our notation the qubit result of Yu and Oh~\cite{yuoh2014}
[Eqs.~(1) and (2)] reads, for $(E_1,E_2)\in[0,2]^2$,
\begin{equation}\label{pair:individualsupport}
 (E_1^2,E_2^2)\in\mathcal A_\delta
 \iff rE_1+pE_2\geq \kappa_\delta-1\quad\forall\theta .
\end{equation}
The points of $\operatorname{Min}\mathcal A_\delta$ are $(e_1^2,e_2^2)$, where
\begin{equation}\label{fd:errors}
 e_1(\delta,\theta)=\frac{r+\delta p}{\kappa_\delta}-r,\quad
 e_2(\delta,\theta)=\frac{p+\delta r}{\kappa_\delta}-p .
\end{equation}
At the same $\theta$ the pair $(e_1,e_2)$ saturates the bound,
\begin{equation}\label{pair:support-equality}
 re_1+pe_2=\kappa_\delta-1 .
\end{equation}
The errors $\epsilon_a,\epsilon_b$ of Yu and Oh equal $E_1,E_2$
even for biased marginals. Bullock and Busch~\cite{bullock2018}
derive \eqref{fd:errors} for the same metric, twice the norm of
the difference of the $+1$ effects [Eqs.~(15), (16), and (30)
of the cited preprint]. In both parametrizations
$\varphi=\pi/2-\theta$ and the sine of the angle between the
target Bloch vectors is $\delta$. For $g<0$ the sign reversal
above gives the acute angle used in Ref.~\cite{bullock2018}.
The proof below also establishes the qubit result by taking
$\mathcal H=K$.

Differentiating \eqref{fd:errors} gives
\begin{equation}\label{pair:derivatives}
 \partial_\theta(e_1,e_2)
 =\left(1-\frac{1-\delta^2}{\kappa_\delta^3}\right)(p,-r).
\end{equation}
For $\delta>0$ the prefactor is positive, so $e_1$ increases
strictly from $0$ to $\delta$ and $e_2$ decreases strictly from
$\delta$ to $0$.

\emph{A joint measurement on the full space.}
On each $K$, use its signed $g$ and $\delta=\delta_K$ in the
formulas above. Set $\chi=g/\kappa_\delta$ and rotate the Pauli axes,
\[
 U_1=(r+e_1)Z-\chi pX,\qquad U_2=\chi pZ+(r+e_1)X .
\]
By \eqref{fd:errors} and $g^2+\delta^2=1$, $(r+e_1)^2+\chi^2p^2=1$.
Inverting this rotation gives
\[
 A_1|_K=(r+e_1)U_1+\chi pU_2,\quad
 A_2|_K=\chi rU_1+(p+e_2)U_2 .
\]
For $\mu,\nu=\pm1$, put $T_{\mu\nu}=\mu rU_1+\nu pU_2$.
In these axes the joint measurement of Yu and Oh~\cite{yuoh2014}
[Eqs.~(3) and (4) with $c=\chi$] takes the form
\begin{equation}\label{pair:parent}
 G_{\mu\nu}^{(K)}(\theta)=\tfrac14(1+\mu\nu\chi)(I_K+T_{\mu\nu}).
\end{equation}
Since $U_1$ and $U_2$ anticommute, $T_{\mu\nu}^2=I_K$.
Together with $|\chi|<1$ this gives positivity. The effects sum
to $I_K$ and their signed sums give
\begin{subequations}
\begin{equation}\label{pair:marginals}
 N_1^{(K)}=rU_1+\chi pU_2,\quad N_2^{(K)}=\chi rU_1+pU_2 .
\end{equation}
Comparing the coefficients with those of the targets gives
\begin{equation}\label{pair:residuals}
 N_j^{(K)}-A_j|_K=-e_jU_j .
\end{equation}
\end{subequations}

Let $P_{\mu\nu}$ be the joint spectral projections on $\ker S$.
Use the same $\theta$ on every plane to form the canonical joint
measurement
\begin{equation}\label{fd:full-parent}
 G^{\rm can}_{\mu\nu}(\theta)=P_{\mu\nu}\oplus
 \bigoplus_K G_{\mu\nu}^{(K)}(\theta).
\end{equation}
This measurement is independent of the choice of reducing
planes. On $(\ker S)^\perp$, the block formulas apply by
functional calculus with $C,S$ in place of $g,\delta$ and
$A_1,(A_2-CA_1)S^{-1}$ in place of $Z,X$.

\begin{theorem}[Critical-plane reduction]\label{fd:boundary}
For any incompatible sharp binary pair, the individual error
region equals that on any critical plane,
$\mathcal A=\mathcal A_{\Delta_*}$. Its Pareto boundary is
\begin{equation}\label{fd:individual}
 \operatorname{Min}\mathcal A
 =\{(e_j(\Delta_*,\theta)^2)_{j=1,2}:0\leq\theta\leq\pi/2\}.
\end{equation}
For $\alpha_1,\alpha_2>0$ there is a unique
$\theta_*\in(0,\pi/2)$ at which the two weighted coordinates
on this curve agree. Their common value is
\begin{equation}\label{fd:balance}
 t=s_*=\alpha_1e_1(\Delta_*,\theta_*)^2
  =\alpha_2e_2(\Delta_*,\theta_*)^2 .
\end{equation}
The Pareto-optimal common-state error vectors fill the segment
\begin{equation}\label{fd:common}
 \operatorname{Min}\mathcal C_\alpha
 =D_\alpha=\{y\geq0:\alpha_1y_1+\alpha_2y_2=t\}.
\end{equation}
As $\theta$ varies, \eqref{fd:full-parent} realizes the entire
individual boundary. At $\theta_*$ it is scalar optimal.
Every scalar-optimal joint measurement has $Q^{\rm ind}(N)=Q$
and compresses on each critical plane to \eqref{pair:parent}
at $\theta_*$. On any one such plane the same family of pure
maximizing states traces the segment for every scalar-optimal
joint measurement.
\end{theorem}

\begin{proof}
\emph{Individual evaluation.}
Write $\kappa_*=\kappa_{\Delta_*}$ and $e_j^*=e_j(\Delta_*,\theta)$.
Fix any critical plane $K$ and compress an arbitrary $G$ and
its marginal residuals to $K$, obtaining $G'_{\mu\nu}$ and $H'_j$.
The compressed effects form a POVM and $\|H'_j\|\leq E_j\leq2$.
For each $\theta$, the axes on $K$ give
\begin{equation}\label{pair:critical-support}
\begin{aligned}
 rE_1+pE_2
 &\geq-\tfrac12\operatorname{Tr}_K(rU_1H'_1+pU_2H'_2)\\
 &=\kappa_*-\tfrac12\sum_{\mu,\nu}\operatorname{Tr}_K(T_{\mu\nu}G'_{\mu\nu})\\
 &\geq \kappa_*-1 .
\end{aligned}
\end{equation}
In the eigenbasis of $U_j$, $-\tfrac12\operatorname{Tr}_K(U_jH'_j)$
is half the difference of two diagonal entries of $H'_j$ in
$[-E_j,E_j]$. The target coordinates contribute
$1+re_1^*+pe_2^*=\kappa_*$ by \eqref{pair:support-equality}, and
\eqref{eq:parent-definition} gives the sum over outcomes.
Since $G'_{\mu\nu}\geq0$ and $T_{\mu\nu}\leq I_K$, each trace in
the sum is at most $\operatorname{Tr}_K G'_{\mu\nu}$. These bounds
sum to two.

Conversely, suppose $(E_1,E_2)\in[0,2]^2$ satisfies the inequalities
in \eqref{pair:individualsupport} for $\delta=\Delta_*$.
Choose $\theta$ with $e_1^*=\min\{E_1,\Delta_*\}$ by
\eqref{pair:derivatives}. If $\theta=\pi/2$, then $e_2^*=0$.
Otherwise, at every $\theta'\in(\theta,\pi/2)$ we have
$e_1(\Delta_*,\theta')>E_1$. Comparing \eqref{pair:individualsupport}
with \eqref{pair:support-equality} at $\theta'$ gives
$E_2>e_2(\Delta_*,\theta')$. Letting $\theta'\downarrow\theta$
yields $E_2\geq e_2^*$, including $E_2\geq\Delta_*$ when $E_1=0$.

The direct sum \eqref{fd:full-parent} has residual norms $e_j^*$.
By \eqref{pair:residuals}, each norm is the largest
$e_j(\delta_K,\theta)$ over all planes, attained on every critical
plane since
\begin{equation}\label{fd:monotonicity}
 \partial_\delta(e_1,e_2)
 =\kappa_\delta^{-3}\bigl(p^2(p+\delta r),r^2(r+\delta p)\bigr)\geq0 .
\end{equation}
The independent readouts of Sec.~\ref{sec:framework} now
give the prescribed $E_j$ both on the full space and on a
critical plane alone. This proves \eqref{pair:individualsupport}
and $\mathcal A=\mathcal A_{\Delta_*}$. Every attainable
vector bounds a point of the squared curve from above, and
distinct points on the curve are incomparable by
\eqref{pair:derivatives}. This proves \eqref{fd:individual},
including $(0,\Delta_*^2)$ and $(\Delta_*^2,0)$.

\emph{Minimum worst-case common loss.}
By \eqref{pair:derivatives}, $\alpha_1(e_1^*)^2$ increases strictly
from zero and $\alpha_2(e_2^*)^2$ decreases strictly to zero.
Their maximum is minimized at their unique crossing
$\theta_*\in(0,\pi/2)$, with value $s_*$ by
\eqref{fd:individual} and \eqref{eq:individual-bound}.

For the marginals $N^{\rm can}(\theta)$ of \eqref{fd:full-parent},
the expectations of $U_1,U_2$ on each plane range over the unit
disk because their Bloch vectors are orthogonal. By
\eqref{pair:residuals} the maximum loss on $K$ is
$\max_j\alpha_j e_j(\delta_K,\theta)^2$. On $\ker S$ the loss
vanishes. Even for states with coherence between blocks, the
block diagonal residuals give a convex combination of the
residual means on the occupied blocks. Convexity of the loss
in these means bounds it by the largest block maximum, attained
on a critical plane by \eqref{fd:monotonicity}. Thus
\begin{equation}\label{fd:directsum}
 W_\alpha(N^{\rm can}(\theta))=\max_j\alpha_j(e_j^*)^2 .
\end{equation}
At $\theta_*$ this gives $t\leq s_*$, proving \eqref{fd:balance}
by \eqref{eq:individual-bound}.

\emph{Equality on a critical plane.}
Fix $0<\theta<\pi/2$ and any $G$ for which $E_j=e_j^*$ for
both $j$. Equation~\eqref{pair:support-equality} forces equality
throughout \eqref{pair:critical-support}. Since $r,p>0$, each
trace bound for $H'_j$ is tight. The $\pm1$ eigenvectors of
$U_j$ have expectations $\mp E_j$ for $H'_j$, hence also for
$H_j$. They attain the spectral bounds of $H_j$ and are
therefore eigenvectors on the full space. Thus $K$ reduces
both marginals, $H'_j=-E_jU_j$, and the compressed marginals
are fixed by \eqref{pair:marginals} and \eqref{pair:residuals}.

Each effect also attains its trace bound, so
$\operatorname{Tr}_K[(I_K-T_{\mu\nu})G'_{\mu\nu}]=0$.
By positivity, $G'_{\mu\nu}$ is supported on the $+1$ eigenline
of $T_{\mu\nu}$. Since $T_{-\mu,-\nu}=-T_{\mu\nu}$, opposite outcomes
have orthogonal supports. By \eqref{eq:parent-definition} and
\eqref{pair:marginals},
\[
 \begin{aligned}
 2(G'_{\mu\nu}-G'_{-\mu,-\nu})
 &=\mu N_1^{(K)}+\nu N_2^{(K)}\\
 &=(1+\mu\nu\chi)T_{\mu\nu}.
 \end{aligned}
\]
Multiplication by $(I_K+T_{\mu\nu})/2$ isolates $2G'_{\mu\nu}$
on the left. Comparing with \eqref{pair:parent} gives, on every critical plane,
\begin{equation}\label{pair:certificate}
 G'_{\mu\nu}=G_{\mu\nu}^{(K)}(\theta),\qquad H'_j=-e_j^*U_j .
\end{equation}

\emph{Coverage by a single measurement.}
Set $\theta=\theta_*$. By \eqref{eq:fixed-device-bounds} and
\eqref{fd:balance}, any scalar-optimal $N$ satisfies
$E_j^2\leq t/\alpha_j=(e_j^*)^2=Q_j$. Since $Q$ is Pareto
optimal by \eqref{fd:individual}, equality holds for both $j$.
Hence \eqref{pair:certificate} applies to every $G$ realizing $N$.

\begin{samepage}
Fix a critical plane $K$. For $0\leq z\leq1$, the pure state
\begin{equation}\label{fd:coverage-state}
 \rho_z=\tfrac12(I_K+\sqrt z\,U_1+\sqrt{1-z}\,U_2)\oplus0_{K^\perp}
\end{equation}
has expectations $\sqrt z,\sqrt{1-z}$ for the two axes.
Every scalar-optimal $G$ therefore gives
\[
 q^N(\rho_z)=\bigl(zQ_1,(1-z)Q_2\bigr).
\]
\end{samepage}
Their weighted loss is $t$, so these states maximize the loss
and cover the entire intercept segment. Thus the segment equals
$D_\alpha$. Any other $y\in\mathcal C_\alpha$ has
$\alpha\cdot y>t$ and is dominated by $ty/(\alpha\cdot y)$
on the segment, proving \eqref{fd:common}.
\end{proof}

\subsection{Intercepts and scalar optimality}\label{fd:consequences}

\emph{Boundary correspondence.}
For a pair, \eqref{fd:balance} identifies the two intercepts
$Q_j=t/\alpha_j$ with $e_j(\Delta_*,\theta_*)^2$. Thus
\begin{equation}\label{fd:correspondence}
 \begin{gathered}
 Q\in\operatorname{Min}\mathcal A,\\
 \operatorname{Min}\mathcal C_\alpha
 =\left\{y\geq0:\frac{y_1}{Q_1}+\frac{y_2}{Q_2}=1\right\}.
 \end{gathered}
\end{equation}

At fixed weights the individual Pareto boundary determines
$s_*$ by \eqref{eq:individual-bound}, hence $t$ and the segment
by \eqref{fd:balance} and \eqref{fd:common}. This holds even
for pairs in different dimensions.

\begin{figure}[!tbp]
\centering
\includegraphics[width=\columnwidth]{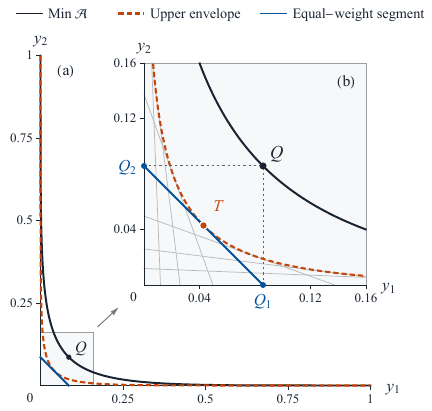}
\caption{Squared errors for an orthogonal qubit pair ($\Delta_*=1$).
(a) The individual Pareto curve $((1-\cos\theta)^2,(1-\sin\theta)^2)$
and the dashed upper envelope of the common-state Pareto segments
\eqref{fd:correspondence} share limiting endpoints.
(b) Enlargement of the shaded square. The equal-weight segment
touches the envelope at $T=Q/2$ (Appendix~\ref{app:envelope}).
Its intercepts give the individual errors of the unique
scalar-optimal joint measurement on this qubit. The dotted
guides meet at $Q$. Varying the maximizing state traces the blue
segment. Gray lines show segments for other weight ratios.}
\label{fig:pair}
\end{figure}

Conversely, each strictly positive $Q$ on \eqref{fd:individual}
determines one segment. The ratio $\alpha_1/\alpha_2=Q_2/Q_1$
is necessary and sufficient to balance its coordinates. Neither
endpoint of the individual curve can balance positive weights.
The segment joins the axis projections of $Q$ and
$\alpha\cdot Q=2t$ (Fig.~\ref{fig:pair}). At $y$ on the segment,
$y_j/Q_j=\alpha_j y_j/t$ is marginal $j$'s share of the loss.

\Needspace{4\baselineskip}
\emph{Realizing a point and covering the segment.}
Fix any $y$ on the segment. Realizing $y$ requires scalar
optimality by \eqref{eq:supporting-bound}. Conversely,
Theorem~\ref{fd:boundary} shows that every scalar-optimal $G$
covers the whole segment. The tuples realizing even one
specified point therefore form exactly $\mathfrak L_\alpha$ in
\eqref{eq:realizing-approximations}, with
\begin{equation}\label{fd:inclusion}
 \mathfrak L_\alpha\subseteq\mathfrak I_Q .
\end{equation}
For any $N\in\mathfrak I_Q$, \eqref{pair:certificate} gives
$q^N(\rho_z)=y$ at $z=y_1/Q_1=1-y_2/Q_2$ in
\eqref{fd:coverage-state}. This state has loss $t$ and is
maximizing exactly when $N\in\mathfrak L_\alpha$.

The tuples in $\mathfrak I_Q$ are exactly those attaining
$s_*$ in \eqref{eq:individual-bound}. Indeed, the largest
weighted individual error is at most $s_*=t$ exactly when
$Q^{\rm ind}(N)\leq Q$. Pareto optimality of $Q$ forces equality.

\Needspace{5\baselineskip}
\emph{When the intercepts suffice.}
For every choice of positive weights, with $S$ as in \eqref{fd:geometry},
\begin{equation}\label{fd:same-devices}
 \mathfrak L_\alpha=\mathfrak I_Q
 \quad\Longleftrightarrow\quad S=\Delta_* I .
\end{equation}
Since $|[A_1,A_2]|=2S$, this condition means that all singular
values of the commutator coincide. If $S=\Delta_* I$, the
critical planes span $\mathcal H$. For any $N\in\mathfrak I_Q$
each plane reduces both marginals by the proof of
\eqref{pair:certificate}. Their restrictions are fixed by
\eqref{pair:marginals} at $\theta_*$, so both sets contain
only $N^{\rm can}(\theta_*)$. This argument determines the
marginals. For a single qubit \eqref{pair:certificate} also
fixes all four joint effects.

Otherwise, some reducing block $K_0$ is a common eigenline
or a noncritical plane. At $\theta_*$ the canonical residuals
on $K_0$ satisfy $\|H_j|_{K_0}\|<\sqrt{Q_j}$ for both $j$,
by exactness on eigenlines and strict monotonicity in
\eqref{fd:monotonicity} on noncritical planes. Modify only
the joint measurement on $K_0$. Mix its first report with a
constant sign opposite to an eigenvalue of $A_1|_{K_0}$. Full
replacement gives residual norm two, so an intermediate mixture
gives $\sqrt{Q_1}$. Choose a state $\rho$ on $K_0$ attaining
$q_1^N(\rho)=Q_1$. If $q_2^N(\rho)=0$, mix the second report
slightly with a constant sign different from the target mean on
$\rho$. Then $q_2^N(\rho)>0$ while the second norm bound stays
strict. The direct sum with the unchanged blocks is compatible.
The critical planes still attain both individual errors, so
$Q^{\rm ind}(N)=Q$, yet
$W_\alpha(N)\geq\alpha_1Q_1+\alpha_2q_2^N(\rho)>t$.
This proves strict inclusion in \eqref{fd:inclusion}.

\emph{The common-state region beyond the segment.}
For a critical plane $K$, let $\mathcal C_\alpha^K$ denote the
common-state error region for the restricted targets. Then
\[
 \mathcal C_\alpha^K\subseteq\mathcal C_\alpha,\qquad
 \operatorname{Min}\mathcal C_\alpha^K=\operatorname{Min}\mathcal C_\alpha .
\]
Theorem~\ref{fd:boundary} gives equality of the boundaries since
$\Delta_*$ is unchanged. Extend any joint measurement on $K$ by
\eqref{fd:full-parent} at $\theta_*$ on $K^\perp$, if present.
The maximum loss on $K$ is at least $t$, and on $K^\perp$ at
most $t$. By the direct-sum argument of \eqref{fd:directsum},
every maximizing state on $K$ remains maximizing, proving inclusion.

The inclusion can be strict. On a common eigenline both
readouts can incur large errors on the same input without
changing either Pareto boundary. Appendix~\ref{app:eigenline}
computes the enlarged region for $(Z\oplus1,X\oplus1)$ and
the range of $W_\alpha(N)$ at $Q^{\rm ind}(N)=Q$.

\section{Pairwise anticommuting targets}\label{anti:section}

\subsection{The expectation ball and the minimum-loss slice}\label{anti:attainment}

Assume $A_iA_j=-A_jA_i$ for $i\ne j$. The vector of target
expectations $u_j=\operatorname{Tr}(\rho A_j)$ ranges over the
Euclidean unit ball~\cite{wehner2008,niekamp2012}. Indeed,
for $v\in\mathbb R^m$, put $v\cdot A=\sum_jv_jA_j$ and write
$|v|$ for the Euclidean norm of $v$.
Since $(v\cdot A)^2=|v|^2I$, we have $v\cdot u\leq|v|$ for
all $v$, hence $|u|\leq1$. Each target is traceless by
conjugation with another, and $\operatorname{Tr}(A_iA_j)=d\delta_{ij}$
by cyclicity. Thus for $|u|\leq1$ the state $(I+u\cdot A)/d$
realizes $u$.

For $|u|=1$, a state has expectations $u$ exactly when it is
supported on the $+1$ eigenspace of $u\cdot A$. Indeed, a vector
$u'$ in the ball satisfies $u\cdot u'=1$ only for $u'=u$.
The traceless involution $u\cdot A$ has a $d/2$-dimensional
$+1$ eigenspace, so a pure state suffices.

\emph{Canonical joint measurement.}
For sharpnesses $\gamma_j\geq0$ with $|\gamma|\leq1$, set
\begin{equation}\label{anti:canonical}
 G_\nu=2^{-m}(I+V_\nu),\qquad V_\nu=\sum_j\nu_j\gamma_j A_j .
\end{equation}
This construction appears for equal sharpnesses in
Ref.~\cite{kunjwal2014}, for single Majorana operators in
Eq.~(13) of Ref.~\cite{mco2025}, and in general in the proof of
Theorem~2.1(a) of Ref.~\cite{eriksson2026}. Positivity follows
from $V_\nu^2=|\gamma|^2I$. Summing over signs gives normalization
and the marginals $N_j=\gamma_j A_j$. Hence
\begin{equation}\label{anti:errors}
 Q_j^{\rm ind}(N)=(1-\gamma_j)^2,\qquad
 q_j^N(\rho)=(1-\gamma_j)^2u_j^2 .
\end{equation}

The loss is a diagonal quadratic form on the ball. Its maximum
is the largest coefficient $\alpha_j(1-\gamma_j)^2$, which is
positive since $m\geq2$ and $|\gamma|\leq1$. The maximizing
vectors are exactly the unit vectors supported on indices
where this coefficient is largest.

\begin{theorem}[Anticommuting targets]\label{anti:common}
The individual Pareto boundary is
\begin{equation}\label{anti:individual}
 \operatorname{Min}\mathcal A
 =\{((1-\gamma_j)^2)_j:\gamma\geq0,\ |\gamma|=1\}.
\end{equation}
The region $\mathcal A$ consists of all $x\in[0,4]^m$ that
bound a point of this surface from above, coordinatewise.
Each Pareto point uniquely determines the marginal tuple
$N_j=\gamma_j A_j$ and is realized by \eqref{anti:canonical}.

For arbitrary positive weights the minimum worst-case common
loss $t=s_*$ is the unique positive solution of
\begin{equation}\label{eq:root}
 \sum_{j=1}^m[1-\sqrt{t/\alpha_j}]_+^2=1 ,
\end{equation}
where $[b]_+=\max\{b,0\}$. The unique scalar-optimal marginal
tuple is $N_j^*=[1-\sqrt{t/\alpha_j}]_+ A_j$. Every joint
measurement with these marginals covers $D_\alpha$ with pure
maximizing states. The slice is the face of the intercept simplex
obtained by setting $y_j=0$ for all $\alpha_j<t$.

With $\alpha_{\min}=\min_j\alpha_j$, the entire intercept
simplex is the common-state Pareto boundary,
\begin{equation}\label{anti:simplex}
 \operatorname{Min}\mathcal C_\alpha=D_\alpha
 =\{y\geq0:\alpha\cdot y=t\}
\end{equation}
if and only if $t\leq\alpha_{\min}$, or equivalently,
\begin{equation}\label{eq:simplex-condition}
 \sum_{j=1}^m(1-\sqrt{\alpha_{\min}/\alpha_j})^2\leq1 ,
\end{equation}
Equality in \eqref{eq:simplex-condition} corresponds to
$t=\alpha_{\min}$.
\end{theorem}

\begin{proof}
\emph{Individual evaluation.}
Take any joint measurement $G$. Following Eq.~(7) of
Ref.~\cite{mcnulty2026}, normalize each nonzero effect to a
state $\rho_\nu=G_\nu/\operatorname{Tr}(G_\nu)$ with probability
$p_\nu=\operatorname{Tr}(G_\nu)/d$. Omitting zero effects, we
obtain from \eqref{eq:parent-definition}
\begin{subequations}
\begin{equation}\label{anti:score}
 z_j=\frac{\operatorname{Tr}(A_jN_j)}d
 =\sum_\nu p_\nu\nu_j\operatorname{Tr}(\rho_\nu A_j),
 \quad |z|\leq1 .
\end{equation}
Indeed, $z$ is a convex combination of signed expectation
vectors in the unit ball. This norm bound is equivalent to
Eq.~(13) of Ref.~\cite{eriksson2026} and extends the trace
argument for equal sharpnesses~\cite{kunjwal2014}. When $|z|=1$,
strict convexity of the ball forces every vector in the average
to equal $z$. In particular,
$\operatorname{Tr}(\rho_\nu A_j)=\nu_j z_j$ for every nonzero
effect.

For $H_j=N_j-A_j$, the identity $A_j^2=I$ and Cauchy--Schwarz
for the Hilbert--Schmidt inner product give
\begin{equation}\label{anti:residual-bound}
 1-z_j=-\frac{\operatorname{Tr}(A_jH_j)}d
 \leq\sqrt{\frac{\operatorname{Tr}(H_j^2)}d}\leq\|H_j\|.
\end{equation}
\end{subequations}
The first inequality is tight exactly for $H_j=-cA_j$ with
$c\geq0$. The second compares the mean and largest eigenvalues of
$H_j^2$, with equality exactly when $H_j^2=\|H_j\|^2 I$.
Thus equality throughout means $H_j=-\|H_j\|A_j$.

Since $|z|\leq1$, we can increase one coordinate of
$(|z_j|)_j$ if necessary to obtain a unit vector $\gamma\geq0$.
Then $0\leq1-\gamma_j\leq1-z_j\leq\|H_j\|$. Thus
\eqref{anti:canonical} realizes a point of \eqref{anti:individual}
no larger than $Q^{\rm ind}(N)$.

Conversely, fix a unit vector $\gamma\geq0$. Suppose
$\|H_j\|\leq1-\gamma_j$ for every $j$ with $\gamma_j>0$,
without yet imposing bounds at the other indices. Then
$z_j\geq\gamma_j$ on the support of $\gamma$ by
\eqref{anti:residual-bound}, so
\begin{equation}\label{anti:saturation}
 1=|\gamma|^2\leq\gamma\cdot z\leq|z|\leq1 .
\end{equation}
Equality in Cauchy--Schwarz gives $z=\gamma$. At any index
where $\|H_j\|\leq1-\gamma_j$, including an index with
$\gamma_j=0$ if this bound holds there, \eqref{anti:residual-bound}
now forces $\|H_j\|=1-\gamma_j$ and $N_j=\gamma_j A_j$.
In particular, a tuple with individual errors at most
$((1-\gamma_j)^2)_j$ has these marginals for \emph{all} $j$.
This proves Pareto optimality and uniqueness on
\eqref{anti:individual}. The independent readouts of
Sec.~\ref{sec:framework} give the entire individual region.

\emph{Minimum worst-case common loss.}
For a unit $\gamma\geq0$ and $s\geq0$ we have
\[
 \max_j\alpha_j(1-\gamma_j)^2\leq s
 \iff \gamma_j\geq[1-\sqrt{s/\alpha_j}]_+\quad\forall j .
\]
By \eqref{eq:individual-bound} and \eqref{anti:individual},
$s_*$ is the least $s$ for which these lower bounds can be met.
This is possible exactly when their squared norm
$f(s)=\sum_j[1-\sqrt{s/\alpha_j}]_+^2$ is at most one,
since we may increase a coordinate to reach unit norm.
The function $f$ decreases continuously and strictly from $m$
to zero on $[0,\max_j\alpha_j]$ and vanishes thereafter. Hence $s_*$ is the
unique positive solution of $f(s)=1$.

At $s_*$ the lower bounds form a unit vector and hence fix
$\gamma$ uniquely. The canonical joint measurement gives
\begin{subequations}
\begin{equation}\label{anti:rigid}
 N_j^*=\gamma_j A_j,\qquad
 \gamma_j=[1-\sqrt{s_*/\alpha_j}]_+ .
\end{equation}
Since $\alpha_j(1-\gamma_j)^2=\min\{s_*,\alpha_j\}$,
\eqref{anti:errors} yields
\begin{equation}\label{anti:gap}
 s_*-\alpha\cdot q^{N^*}(\rho)
 =s_*(1-|u|^2)+\sum_{\alpha_j<s_*}(s_*-\alpha_j)u_j^2 .
\end{equation}
\end{subequations}
Both terms are nonnegative. Thus
\[
 s_*\leq t\leq W_\alpha(N^*)\leq s_* ,
\]
proving \eqref{eq:root} and scalar optimality of $N^*$.

\emph{Uniqueness of the scalar-optimal marginals.}
Let $N$ be any scalar-optimal tuple. For $\alpha_j\geq t$,
\eqref{eq:fixed-device-bounds} gives
$\|H_j\|\leq\sqrt{t/\alpha_j}=1-\gamma_j$ with $\gamma$
from \eqref{anti:rigid}. These indices include the support of
$\gamma$, so \eqref{anti:saturation} forces $z=\gamma$.
The equality argument following \eqref{anti:saturation} gives
$N_j=N_j^*$ whenever $\alpha_j\geq t$, including $N_j=0$
at $\alpha_j=t$.

If $\alpha_k<t$, the bound $\sqrt{t/\alpha_k}$ exceeds one
and $z_k=0$ alone leaves $N_k$ undetermined. Now use the states
$\rho_\nu$ in \eqref{anti:score}. Since $|z|=1$, their target
expectations are $\nu_j\gamma_j$. On each such state the
marginals already determined contribute
\[
 \sum_{\alpha_j\geq t}\alpha_j q_j^N(\rho_\nu)
 =t\sum_{\alpha_j\geq t}\gamma_j^2=t .
\]
Since $W_\alpha(N)=t$ and $\alpha_k>0$, we have
$q_k^N(\rho_\nu)=0$. The target mean $\nu_k\gamma_k$ also
vanishes, so $\operatorname{Tr}(G_\nu N_k)=0$ for every $\nu$.
By \eqref{eq:parent-definition},
\[
 \operatorname{Tr}(N_k^2)=\sum_\nu\nu_k\operatorname{Tr}(G_\nu N_k)=0 ,
\]
so $N_k=0$. This fixes all marginals of every scalar-optimal
joint measurement.

\emph{Coverage of the slice.}
By \eqref{eq:supporting-bound}, every realization of a slice
point has marginals $N^*$. Equation~\eqref{anti:gap} shows that
a state maximizes their loss exactly when $|u|=1$ and $u_j=0$
for $\alpha_j<t$. Then $\alpha_j q_j^{N^*}(\rho)=tu_j^2$
for every $j$. It follows that
\begin{equation}\label{anti:slice}
 D_\alpha=\{y\geq0:\alpha\cdot y=t,\ y_j=0\text{ if }\alpha_j<t\}.
\end{equation}
For the reverse inclusion, take any $y$ on the right and
set $u_j=\pm\sqrt{\alpha_j y_j/t}$ with independent signs.
This gives a unit vector with the required support. Any unit
$+1$ eigenvector of $u\cdot A$ realizes $y$ for every joint
measurement with marginals $N^*$. At $\alpha_j=t$, the marginal
$N_j^*=0$ reports a fair sign, yet an eigenstate of $A_j$ gives
$y_j=1$ and places the entire loss on this marginal.

\emph{When the slice fills the simplex.}
If $t\leq\alpha_{\min}$, \eqref{anti:slice} gives the entire
intercept simplex. Every $y\in\mathcal C_\alpha$ with
$\alpha\cdot y>t$ is dominated by $ty/(\alpha\cdot y)\in D_\alpha$.
Conversely, if $\alpha_k<t$, the vertex on axis $k$ of the
intercept simplex is unattainable by \eqref{anti:slice}. This
excludes \eqref{anti:simplex}. Theorem~\ref{anti:off} will show
that the resulting proper face is also a strict subset of the
Pareto boundary.

Finally, $t\leq\alpha_{\min}$ is equivalent to
$f(\alpha_{\min})\leq f(t)=1$ by strict decrease of $f$.
This is \eqref{eq:simplex-condition} since
$\alpha_{\min}\leq\alpha_j$ for all $j$, with equality in
\eqref{eq:simplex-condition} exactly at $t=\alpha_{\min}$.
\end{proof}

\emph{Explicit computation of $t$.}
Order the weights temporarily so $\alpha_1\geq\cdots\geq\alpha_m$.
Count the $k$ indices with $f(\alpha_j)<1$, equivalently
$\alpha_j>t$. Since each term in \eqref{eq:root} is less than
one, $k\geq2$. Put $a_k=\sum_{j=1}^k\alpha_j^{-1/2}$ and
$b_k=\sum_{j=1}^k\alpha_j^{-1}$. Then \eqref{eq:root} becomes
$b_kt-2a_k\sqrt t+k-1=0$. As $b_k\sqrt t<a_k$ term by term,
$\sqrt t$ is the smaller root, giving
\begin{equation}\label{eq:explicit}
 t=\left(\frac{k-1}{a_k+\sqrt{a_k^2-(k-1)b_k}}\right)^2 .
\end{equation}
Alternatively, try $2\leq k\leq m$ and retain the real candidate
with $\alpha_{k+1}\leq t<\alpha_k$, setting $\alpha_{m+1}=0$.
Once the strict count is known, including any weights equal to
$t$ in the sums and the count leaves \eqref{eq:explicit} unchanged.
They add zero to \eqref{eq:root} and preserve $b_k\sqrt t<a_k$.
Thus the formula with all $m$ weights applies even at
$t=\alpha_{\min}$.

\Needspace{9\baselineskip}
\subsection{Boundary correspondence and its limits}\label{anti:consequences}

\begin{figure}[!tbp]
\centering
\includegraphics[width=\columnwidth]{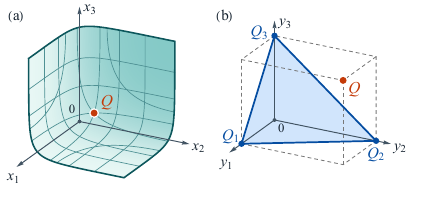}
\caption{Boundary correspondence for an anticommuting triple.
(a) The individual Pareto surface $\sum_j(1-\sqrt{x_j})^2=1$
in the unit cube. Three curves of constant $x_j$ meet at $Q$,
where $Q_j=(1-\gamma_j)^2$ and $\gamma=(12,10,11)/\sqrt{365}$.
(b) For $\alpha_j\propto1/Q_j$ the axis projections of $Q$
span the common-state Pareto triangle \eqref{anti:correspondence}
(shown enlarged). Here $\alpha\cdot Q=3t$. For any fixed
scalar-optimal joint measurement, pure maximizing states cover
the blue triangle. All inputs together fill the tetrahedron
with fourth vertex at the origin.}
\label{fig:triple-intercepts}
\end{figure}

\emph{Intercepts and loss shares.}
Suppose first that $t\leq\alpha_{\min}$. Then every intercept
$Q_j=t/\alpha_j$ lies in $(0,1]$, and \eqref{eq:root} reduces to
$\sum_j(1-\sqrt{Q_j})^2=1$. By \eqref{anti:individual}
and \eqref{anti:simplex},
\begin{equation}\label{anti:correspondence}
 \begin{gathered}
 Q\in\operatorname{Min}\mathcal A,\\
 \operatorname{Min}\mathcal C_\alpha=D_\alpha
 =\left\{y\geq0:\sum_{j=1}^m\frac{y_j}{Q_j}=1\right\}.
 \end{gathered}
\end{equation}
The axis projections of $Q$ are the vertices of this simplex
(Fig.~\ref{fig:triple-intercepts}), including those with
$Q_j=1$ at $\alpha_j=t$. As for pairs, the barycentric coordinates
$y_j/Q_j=\alpha_j y_j/t$ are the marginals' shares of the loss.

Conversely, each strictly positive $Q\in\operatorname{Min}\mathcal A$
determines a unique weight ratio. The intercept condition requires
$\alpha_j=c/Q_j$ with $c>0$, and these weights indeed give
$t=c\leq\alpha_{\min}$ by \eqref{anti:individual} and \eqref{eq:root}.

\emph{Realizations at arbitrary weights.}
Return to unrestricted positive weights. By
Theorem~\ref{anti:common}, \eqref{anti:errors}, and
\eqref{anti:rigid}, the individual Pareto point $x^*$ of the
scalar-optimal tuple satisfies
\begin{equation}\label{anti:same-devices}
 \begin{gathered}
 x_j^*=Q_j^{\rm ind}(N^*)=\min\{Q_j,1\},\\
 \mathfrak L_\alpha=\mathfrak I_{x^*}=\{N^*\}.
 \end{gathered}
\end{equation}
For any specified $y\in D_\alpha$, a tuple $N$ realizes $y$
exactly when $Q^{\rm ind}(N)=x^*$. Indeed, realizing $y$ forces
$N=N^*$, and every joint measurement with these marginals covers
the slice with pure maximizing states.

In contrast, $N$ attains $s_*$ in \eqref{eq:individual-bound}
exactly when $Q^{\rm ind}(N)\leq Q$, since $s_*=t$. For
$t\leq\alpha_{\min}$, Pareto optimality of $Q=x^*$ forces equality
and hence scalar optimality. If $\alpha_k<t$, the intercept
$Q_k>1$ exceeds $x_k^*=1$. The biased readout in the proof of
Theorem~\ref{anti:off} exploits this difference to attain $s_*$
with $W_\alpha(N)>t$.

\emph{Changing the weights at fixed marginals.}
First consider \emph{all} inputs for $N^*$. Since
$q_j^{N^*}(\rho)=x_j^*u_j^2$ and $u$ ranges over the unit ball,
\[
 \{q^{N^*}(\rho):\rho\text{ a state}\}
 =\left\{y\geq0:\sum_j y_j/x_j^*\leq1\right\}.
\]
For the reverse inclusion take $u_j=\sqrt{y_j/x_j^*}$,
which is well defined since $x_j^*>0$.
This simplex lies in $\alpha\cdot y\leq t$. The common-state
region, which uses maximizing states for all compatible tuples,
lies in $\alpha\cdot y\geq t$. Their intersection is exactly
$D_\alpha$.

Now raise each weight below $t$ to $t$, setting
\begin{equation}\label{anti:raised}
 \widetilde\alpha_j=\max\{\alpha_j,t\}=t/x_j^* .
\end{equation}
The changed terms in \eqref{eq:root} still vanish at $t$, so
$t(\widetilde\alpha)=t\leq\widetilde\alpha_{\min}$.
Equations~\eqref{anti:rigid} and \eqref{anti:gap} show that
$N^*$ and $x^*$ stay fixed while maximality now requires only
$|u|=1$. For each $\alpha_j<t$, eigenstates of $A_j$ now
maximize the loss, whereas previously $u_j=0$ was required.
By \eqref{anti:correspondence}, $D_{\widetilde\alpha}=
\operatorname{Min}\mathcal C_{\widetilde\alpha}$ is the facet
opposite the origin, with intercepts $x^*$. The original slice
$D_\alpha$ is its face obtained by setting $y_j=0$ for
$\alpha_j<t$ and retaining the vertices for $\alpha_j=t$.

\Needspace{7\baselineskip}
\emph{Tradeoffs beyond the slice.}
At least two weights exceed $t$, so $t>\alpha_{\min}$ requires
$m\geq3$. We now return to the original weights and show that a
small error in any one coordinate of weight below $t$ allows
simultaneous reductions in all positive errors of a slice point.

\begin{theorem}[Pareto points beyond the slice]\label{anti:off}
If $t>\alpha_{\min}$,
\[
 D_\alpha\subsetneq\operatorname{Min}\mathcal C_\alpha .
\]
Every $x\in\operatorname{Min}\mathcal C_\alpha\setminus D_\alpha$ satisfies
\begin{subequations}
\begin{equation}\label{anti:allocation}
 \sum_{\alpha_j\geq t}\alpha_j x_j<t<\alpha\cdot x .
\end{equation}
For any compatible marginal tuple $N$ realizing such an $x$,
\[
 N\ne N^*,\qquad Q^{\rm ind}(N)\notin\operatorname{Min}\mathcal A .
\]

Fix any $y^*\in D_\alpha$ and any $k$ with $\alpha_k<t$,
so $y_k^*=0$. For every sufficiently small $s>0$ there exists
an additional Pareto point $x$ outside $D_\alpha$ such that
\begin{equation}\label{anti:local-bounds}
 x_k=s,\qquad
 \frac{y_j^*}{Q_k^2}s\leq y_j^*-x_j<\frac{\alpha_k}{\alpha_j}s
 \quad(j\ne k).
\end{equation}
\end{subequations}
All positive coordinates of $y^*$ decrease but stay positive.
All zero coordinates except $k$ remain zero, and $x\to y^*$
as $s\downarrow0$. The excess loss satisfies
\[
 0<\alpha\cdot x-t\leq\alpha_k(1-1/Q_k)s.
\]
\end{theorem}

\begin{proof}
\emph{Loss allocation.}
For all $y\geq0$ and positive weights,
\begin{equation}\label{anti:slice-test}
 (\exists z\in D_\alpha:\ z\leq y)
 \quad\Longleftrightarrow\quad
 \sum_{\alpha_j\geq t}\alpha_j y_j\geq t .
\end{equation}
If $z\in D_\alpha$ and $z\leq y$, \eqref{anti:slice} gives
the stated bound. Conversely, if the sum on the right is
$h\geq t$, set $z_j=ty_j/h$ for $\alpha_j\geq t$ and $z_j=0$
otherwise. Then $z\leq y$ and $z\in D_\alpha$.

Now let $x\in\operatorname{Min}\mathcal C_\alpha\setminus D_\alpha$.
Any $z\in D_\alpha$ with $z\leq x$ would dominate $x$ since
$z\ne x$. Thus \eqref{anti:slice-test} gives the first inequality
in \eqref{anti:allocation}, and \eqref{eq:supporting-bound}
and \eqref{eq:minimum-loss-slice} give the second.
In particular, $x_k>0$ for some $k$ with $\alpha_k<t$.

\emph{Realizations.}
If $N$ realizes $x$, then $W_\alpha(N)=\alpha\cdot x>t$,
so $N\ne N^*$. If $N$ were individually Pareto optimal,
Theorem~\ref{anti:common} would force $N_j=\eta_j A_j$ for a
unit vector $\eta\geq0$. For the index $k$ just found,
$x_k>0$ implies $u_k\ne0$ on the realizing state. Since that
state maximizes the diagonal quadratic form in \eqref{anti:errors},
its $k$th coefficient must be maximal. This gives the contradiction
\[
 t<W_\alpha(N)=\alpha_k Q_k^{\rm ind}(N)\leq\alpha_k<t .
\]

\emph{An attainable vector from a biased readout.}
Fix $y^*$ and $k$ as in the statement. For $N^*$ the canonical
joint measurement \eqref{anti:canonical} has $\gamma_k=0$ and
$G_\nu$ is independent of $\nu_k$. Set
\[
 G_\nu^{(b)}=(1+b\nu_k)G_\nu,\qquad
 0<b<\min\{1,\sqrt{Q_k}-1\}.
\]
These effects are positive. Summing over $\nu_k$ still gives
$2G_\nu$, preserving normalization and all marginals
$N_j^{(b)}=N_j^*$ for $j\ne k$. The $k$th sign is drawn
independently with probabilities $(1\pm b)/2$, so $N_k^{(b)}=bI$.

Only the $k$th individual error changes, to $(1+b)^2<Q_k$.
Thus $Q^{\rm ind}(N^{(b)})\leq Q$ and $N^{(b)}$ still attains
$s_*$. Fixing the target mean $u_k=v$, $|v|\leq1$, gives
\begin{equation}\label{anti:perturbation}
 \max_{\rho:\,u_k=v}\alpha\cdot q^{N^{(b)}}(\rho)
 =t(1-v^2)+\alpha_k(b-v)^2 .
\end{equation}
Indeed, by \eqref{anti:gap} the unchanged terms contribute at
most $t(1-v^2)$, with equality exactly when
$\sum_{\alpha_j\geq t}u_j^2=1-v^2$. To attain the bound for
each $v$ while retaining the relative contributions at $y^*$, take
\[
 u_k=v,\qquad u_j^2=(1-v^2)y_j^*/Q_j\quad(j\ne k).
\]
By \eqref{anti:slice} this is a unit vector with the required
support, realized by a pure state. The quadratic in
\eqref{anti:perturbation} is strictly concave since $\alpha_k<t$.
Its maximum occurs at $v=-b/(Q_k-1)\in(-1,0)$ because
$b<\sqrt{Q_k}-1<Q_k-1$. At this value
$W_\alpha(N^{(b)})=t(1-bv)>t$. Using $b-v=-Q_kv$ for the
biased marginal and \eqref{anti:errors} for the others gives
the following vector $y\in\mathcal C_\alpha$,
\[
 y_k=Q_k^2v^2,\qquad y_j=(1-v^2)y_j^*\quad(j\ne k).
\]

\emph{Passing to the Pareto boundary.}
The construction establishes attainability of $y$. To obtain
a Pareto point, note that $\sum_{\alpha_j\geq t}\alpha_j y_j
=t(1-v^2)<t$. By \eqref{anti:slice-test} no slice point lies
below $y$. Compactness (Sec.~\ref{sec:framework}) gives
$x\in\operatorname{Min}\mathcal C_\alpha$ with $x\leq y$, so
$x\notin D_\alpha$. This proves strict inclusion. Realizing
$x$ may require different marginals.

Write $s=x_k\leq Q_k^2v^2$. For $j\ne k$,
\[
 y_j^*-x_j\geq v^2y_j^*\geq (y_j^*/Q_k^2)s.
\]
Since $\alpha\cdot x>t=\alpha\cdot y^*$,
\[
 tv^2\leq\sum_{j\ne k}\alpha_j(y_j^*-x_j)
 =\alpha_k s-(\alpha\cdot x-t)<\alpha_k s .
\]
Thus $s>Q_kv^2>0$. Bounding each nonnegative summand gives
the upper bounds in \eqref{anti:local-bounds}. Substituting
$tv^2\geq ts/Q_k^2=\alpha_k s/Q_k$ gives the excess-loss bound.
These inequalities preserve every other zero and give
$0<x_j<y_j^*$ whenever $y_j^*>0$ and $s$ is sufficiently small.
As $b\downarrow0$, $s\to0$ and $x\to y^*$.

\emph{Prescribing the error exactly.}
So far we have obtained positive values of $s$ accumulating
at zero. To pass to an interval, recall that
$y\in\mathcal C_\alpha$ exactly when there exist joint effects
$G_\nu$ with marginals $N$ as in \eqref{eq:parent-definition}
and a state $\rho$ such that
\[
 q^N(\rho)=y,\quad
 \alpha\cdot q^N(\sigma)\leq\alpha\cdot y
 \quad\text{for every state }\sigma .
\]
In fixed dimension, \eqref{eq:loss} makes these conditions
polynomial in the real and imaginary parts of the matrix entries.
Positivity of a Hermitian matrix amounts to nonnegativity of
all principal minors. Excluding a dominating vector in
\eqref{eq:pareto} uses the same membership test. By real
quantifier elimination~\cite{basu2017}, both $\mathcal C_\alpha$
and $\operatorname{Min}\mathcal C_\alpha$ are semialgebraic,
that is, definable by finite Boolean combinations of polynomial
sign conditions with real coefficients.

Project the additional Pareto points satisfying
\eqref{anti:local-bounds} and the excess-loss bound onto
$s=x_k>0$. This projection is semialgebraic by the same
elimination. The finitely many nonzero polynomials in a defining
formula have constant signs on some interval $(0,\varepsilon)$
free of their roots. Since the projection accumulates at zero,
it contains this entire interval. Shrinking $\varepsilon$ if
necessary preserves strict positivity wherever $y_j^*>0$.
\end{proof}

\emph{Coverage by a fixed measurement.}
Together, Theorems~\ref{anti:common} and \ref{anti:off} give
\begin{equation}\label{anti:exhaustion}
 \operatorname{Min}\mathcal C_\alpha=D_\alpha
 \quad\Longleftrightarrow\quad t\leq\alpha_{\min}.
\end{equation}
For every positive $\alpha$, every
$y\in\operatorname{Min}\mathcal C_\alpha$, and every compatible
tuple $N$ realizing $y$, we have
\[
 y\in D_\alpha\iff N=N^*
 \iff Q^{\rm ind}(N)\in\operatorname{Min}\mathcal A .
\]
By \eqref{eq:supporting-bound}, $y\in D_\alpha$ means
$W_\alpha(N)=t$. Equation~\eqref{anti:same-devices} gives
the first equivalence and individual Pareto optimality of $N^*$.
If $y\notin D_\alpha$, Theorem~\ref{anti:off} rules out
individual Pareto optimality.

The threshold also has a consequence for an arbitrary
individually Pareto-optimal $N$. If $\alpha_j=t$ and a maximizing
state gives a positive $j$th error, the $j$th coefficient in
\eqref{anti:errors} must be maximal. Thus
$t\leq W_\alpha(N)=tQ_j^{\rm ind}(N)\leq t$, so $N=N^*$ and
$N_j=0$.

Full coverage requires realizing a slice point, hence $N=N^*$.
Every $G$ with these marginals realizes exactly $D_\alpha$
on its maximizing states, and pure states suffice. By
\eqref{anti:exhaustion}, a fixed $G$ therefore covers the full
boundary if and only if $N=N^*$ and $t\leq\alpha_{\min}$.

\emph{Recovering realizations.}
For algebraic target entries, weights, and a prescribed attainable
vector, the polynomial test in Theorem~\ref{anti:off} also
recovers joint effects and a maximizing state. Project the
feasible effects and state onto one real coordinate. Test
each real root of the nonconstant polynomials in the resulting
formula and one algebraic sample per complementary interval.
Fix a feasible value and repeat. Each choice admits a completion.
One can impose purity by $\rho^2=\rho$ and recover a Pareto
point and its realization together by including \eqref{eq:pareto}
and \eqref{anti:local-bounds} with feasible algebraic data.

\emph{Two triples at the same weights.}
For fixed $m$, Theorem~\ref{anti:common} determines the entire
individual region and all minimum losses and slices independently
of the representation of the targets. The next result shows
what these data leave undetermined. We display the target
family as an argument of each region and slice.

\begin{theorem}[Distinct common-state boundaries]\label{anti:comparison}
There exist two triples $A,B$ of pairwise anticommuting sharp
binary targets in dimension four with
\[
 \mathcal A(A)=\mathcal A(B)
\]
and, for every positive weight vector $\beta$,
\[
 t_A(\beta)=t_B(\beta),\qquad D_\beta(A)=D_\beta(B),
\]
Yet at the common weight vector
\[
 \alpha=(1,1,c),\qquad c=(1-1/\sqrt2)^2/3,
\]
the common-state Pareto boundaries differ,
\[
 \operatorname{Min}\mathcal C_\alpha(A)\ne
 \operatorname{Min}\mathcal C_\alpha(B).
\]
Only the boundary for $B$ meets the third error axis.
\end{theorem}

\begin{proof}
On two qubits take the Pauli triples ($XY=iZ$)
\begin{equation}\label{anti:two-triples}
 \begin{aligned}
 A&=(X\otimes I,Y\otimes I,Z\otimes I),\\
 B&=(X\otimes I,Y\otimes I,Z\otimes Z).
 \end{aligned}
\end{equation}
The targets within each triple anticommute pairwise.
Equation~\eqref{anti:individual} and the characterization of
$\mathcal A$ in Theorem~\ref{anti:common} give identical
individual regions. Equations~\eqref{eq:root} and
\eqref{anti:slice} give identical $t(\beta)$ and $D_\beta$
for every $\beta>0$.

At the stated $\alpha$, put $L=3c=(1-1/\sqrt2)^2$.
Equation~\eqref{eq:root} gives $t=L$, since the first two
terms are each $1/2$ and the third vanishes. Thus $D_\alpha$
lies in $y_3=0$. A maximizing state with all the loss on the
third marginal would give $(0,0,s)$ with $cs>L$, hence $s>3$.

\emph{Attainment for $B$.}
For signs $\mu,\nu,\xi=\pm1$ put $U_{\mu\nu}=(\mu X+\nu Y)/\sqrt2$
and take
\[
 G_{\mu\nu\xi}=\tfrac18(I+U_{\mu\nu})\otimes(I+\xi U_{-\mu,\nu}).
\]
These effects are positive since the $U_{\mu\nu}$ are Hermitian
involutions. Summing over $\xi$ gives the normalized pair
measurement \eqref{anti:canonical} on the first qubit tensored
with $I$. Taking the signed sums gives
\[
 \begin{aligned}
 N_j&=B_j/\sqrt2\quad(j=1,2),\\
 N_3&=-F,\qquad F=\tfrac12(X\otimes X-Y\otimes Y).
 \end{aligned}
\]
The operator $F$ exchanges $|00\rangle$ and $|11\rangle$ and
vanishes on the negative eigenspace of $B_3$. The Bell state
$(|00\rangle+|11\rangle)/\sqrt2$ has vanishing first two target
means and gives $\langle F\rangle=\langle B_3\rangle=1$, hence
the error vector $(0,0,4)$. For any state write
$z=|\langle B_3\rangle|$, with brackets denoting expectations.
Since $F$ is a contraction on the positive eigenspace of $B_3$
and zero elsewhere,
$|\langle F\rangle|\leq(1+\langle B_3\rangle)/2$.
The expectation ball bounds the sum of the first two errors
by $L(1-z^2)$. The total loss is thus at most
\[
 L(1-z^2)+c\bigl((1+3z)/2\bigr)^2
 =c\bigl[4-\tfrac34(1-z)^2\bigr].
\]
The Bell state attains $4c$, proving $(0,0,4)\in\mathcal C_\alpha(B)$.

\emph{Obstruction for $A$.}
Suppose a joint measurement realizes $(0,0,s)$ for $A$.
Choose a pure maximizing state $\psi$ by Sec.~\ref{sec:framework}.
Put $R=A_3-N_3$ and $2x=\sqrt s$. If necessary, reverse the signs
of the second and third targets together with their reports so
that $\langle R\rangle_\psi=2x$. This preserves all errors and
the identity $A_2=iA_1A_3$. Since $s>3$, we have $x>\sqrt3/2$.
Every state satisfies $c\langle R\rangle^2\leq W_\alpha(N)=4cx^2$.
Thus $\psi$ attains the upper spectral bound of $R$ and
$R\psi=2x\psi$. Put
\[
 \begin{aligned}
 P&=(I+A_3)/2,& E&=(I+N_3)/2,\\
 p&=\langle P\rangle_\psi,& q&=\langle E\rangle_\psi=p-x .
 \end{aligned}
\]
Since $N_3$ is a contraction,
$\|(A_3-2xI)\psi\|^2=\|N_3\psi\|^2\leq1$, giving $2p-1\geq x$.
Set $\phi=A_1P\psi/\sqrt p$ and $v=\langle E\rangle_\phi$.
Anticommutation gives $A_3\phi=-\phi$, so
$\langle R\rangle_\phi=-2v$. Using $A_2=iA_1A_3$ gives
\[
 \langle\phi|A_1|\psi\rangle=\sqrt p,\qquad
 \langle\phi|A_2|\psi\rangle=i\sqrt p .
\]

We first bound the residual matrix elements using maximality
at $\psi$. For $j=1,2$ every state satisfies
$c\langle R\rangle^2+\langle H_j\rangle^2\leq4cx^2$.
Taking the scalar product of $(\sqrt c\langle R\rangle,\langle H_j\rangle)$
with $(1,w)$ gives, by Cauchy--Schwarz for real $w$,
\[
 M_j(w)=2x\sqrt{c(1+w^2)}I-\sqrt c R-wH_j\geq0 .
\]
Write $M=M_j(w)$. Since $M_j(0)\psi=0$ and
$\langle H_j\rangle_\psi=0$, as $w\to0$,
\[
 \frac{M\psi}{w}\to-H_j\psi,\quad
 \frac{\langle M\rangle_\psi}{w^2}\to x\sqrt c,\quad
 \langle M\rangle_\phi\to2\sqrt c(x+v).
\]
Dividing $|\langle\phi|M|\psi\rangle|^2\leq
\langle M\rangle_\phi\langle M\rangle_\psi$ by $w^2$ and
taking the limit gives
\begin{equation}\label{anti:matrix-bound}
 |\langle\phi|H_j|\psi\rangle|^2\leq 2cx(x+v).
\end{equation}

Compatibility supplies a second bound. In
$K=(N_1-iN_2)/\sqrt2$ each joint effect has coefficient
$(\nu_1-i\nu_2)/\sqrt2$ of modulus one. Positivity of each
effect and Cauchy--Schwarz within each group of fixed $\nu_3$ give
\begin{equation}\label{anti:sign-bound}
 \begin{aligned}
 |\langle\phi|K|\psi\rangle|
 &\leq\sum_\nu\sqrt{\langle G_\nu\rangle_\phi\langle G_\nu\rangle_\psi}\\
 &\leq\sqrt{qv}+\sqrt{(1-q)(1-v)},
 \end{aligned}
\end{equation}
since the two groups sum to $E$ and $I-E$. The corresponding
matrix element of $(A_1-iA_2)/\sqrt2$ equals $\sqrt{2p}$.
The triangle inequality and \eqref{anti:matrix-bound} therefore
give, with $k=2\sqrt c$,
\begin{equation}\label{anti:axis-bound}
 \begin{aligned}
 \sqrt{2p}&\leq\sqrt{qv}+\sqrt{(1-q)(1-v)}+k\sqrt{x(x+v)}\\
 &\leq 1+k\left(x+\frac{q}{2(1-k)}\right).
 \end{aligned}
\end{equation}
For the second inequality use
$2\sqrt{qv}\leq q/(1-k)+(1-k)v$ and bound the other two
square roots by the arithmetic means of their factors. Since
$k=(2-\sqrt2)/\sqrt3<(\sqrt3-1)/2<1/2$ and $x+q=p\leq1$,
we obtain
\[
 \sqrt{2p}\leq1+k<\tfrac{1+\sqrt3}{2}
 \leq\sqrt{1+x}\leq\sqrt{2p},
\]
a contradiction. The argument allows arbitrary biases and
couplings between the two copies of the qubit.

\emph{From axis attainment to a Pareto point.}
Only $\mathcal C_\alpha(B)$ meets the third axis. Its intersection
with that axis is compact, so it contains a point $(0,0,s_{\min})$
of least third error, with $3<s_{\min}\leq4$. Any dominating
vector would also lie on this axis. Thus the least point is
globally Pareto optimal. The Bell state supplies the upper
bound of four. The argument does not identify it as a
realization of the least point.
\end{proof}

The operator products in \eqref{anti:two-triples} distinguish
the two representations. For $A$, $-iA_1A_2A_3=I$, the identity
used in the obstruction. For $B$, $-iB_1B_2B_3=I\otimes Z$
has both signs as eigenvalues. The third marginal $-F$ couples
its two eigenspaces, and the maximizing Bell state has coherence
between them.

\section{Conclusions}\label{sec:discussion}

The individual worst-case error of each marginal bounds its
error on every input. These guarantees can be saturated on
different states. To study simultaneous error allocation in a
joint measurement, common-state evaluation records the errors
that occur together on each input maximizing the weighted
loss. Even with the joint measurement fixed, different inputs
can assign the entire maximum loss to different marginals.
At each vertex of the minimum-loss slice, one marginal carries
the loss and all others reproduce their target distributions
on that input.

For incompatible sharp binary pairs, the critical-plane
reduction extends the qubit tradeoff~\cite{yuoh2014} to any
finite dimension. The common-state Pareto boundary is a segment
for every positive weight ratio. For pairwise anticommuting
targets it is the full intercept simplex exactly when the
minimum worst-case common loss satisfies $t\leq\alpha_{\min}$.
In these regimes the strictly positive individual Pareto points
correspond one-to-one to the segments or simplices obtained by
varying the weight ratios. Each individual vector $Q$ gives
the axis intercepts $Q_j=t/\alpha_j$. At a point $y$ on the
corresponding boundary, $y_j/Q_j=\alpha_j y_j/t$ is the
fraction of the loss carried by marginal $j$.

In both classes, every scalar-optimal joint measurement covers
the minimum-loss slice with pure maximizing states. A fixed
measurement covers the entire common-state Pareto boundary
precisely when it is scalar optimal and the slice exhausts
that boundary. For pairs, every scalar-optimal tuple has
individual errors $Q_j$. The converse holds exactly when all
singular values of the commutator coincide
[Eq.~\eqref{fd:same-devices}]. For anticommuting targets,
the individual errors $\min\{Q_j,1\}$ uniquely determine the
scalar-optimal marginals at every positive weight vector
[Eq.~\eqref{anti:same-devices}].

For anticommuting targets with $t>\alpha_{\min}$, a weight
equal to $t$ still gives a vertex of the slice. A smaller
weight forces the corresponding error to vanish throughout
the slice. Raising all such weights to $t$ preserves the
optimal value and marginals and enlarges the set of maximizing
states. The same joint measurement then covers a full Pareto
simplex containing the original slice as a face.

At the original weights, Theorem~\ref{anti:off} identifies
the cost of redistributing error beyond that face. At every
additional Pareto point the marginals of weight at least $t$
contribute less than $t$ while the total loss exceeds $t$.
Starting at any slice point, one can assign any sufficiently
small error $s>0$ to a chosen marginal of weight below $t$.
All previously positive errors then decrease by amounts bounded
above and below by positive multiples of $s$. All other zeros
are preserved, and the excess loss is at most linear in $s$.
Thus in both target classes the common-state Pareto points
realizable by individually Pareto-optimal measurements are
exactly those in the minimum-loss slice.

Theorem~\ref{anti:comparison} shows that the full common-state
Pareto boundary can distinguish operator structures invisible
to the entire individual error region and to all minimum losses
and slices. The two four-dimensional triples have identical
$\mathcal A$ and identical $t(\beta)$ and $D_\beta$ for every
positive $\beta$. Yet at the same weights
$\alpha=(1,1,(1-1/\sqrt2)^2/3)$, only one triple permits a
maximizing state to reproduce the first two target distributions
exactly while placing the full loss on the third marginal.

For that triple the third marginal in our construction couples
the two eigenspaces of $-iB_1B_2B_3$, and the maximizing Bell
state is coherent across them. For the other triple the identity
$-iA_1A_2A_3=I$ fixes the relative phase of the two target
matrix elements used in the proof. The accuracy required of
the first two marginals then conflicts with compatibility
[Eq.~\eqref{anti:axis-bound}]. The distinction between the
triples is established at the exhibited weights. The general
conclusion for $t>\alpha_{\min}$ is the existence of additional
Pareto points for each family.

\begin{acknowledgments}
We acknowledge support from Quantum Science and Technology--National
Science and Technology Major Project (2021ZD0300804).
OpenAI Codex assisted with the mathematical analysis, literature
comparisons, figure code, and preparation of the manuscript.
\end{acknowledgments}

\appendix

\section{Upper envelope for an orthogonal pair}\label{app:envelope}

For $\Delta_*=1$ in Fig.~\ref{fig:pair}, write $r=\cos\theta$,
$p=\sin\theta$, $a=1-r$, and $b=1-p$. Then $\kappa_1=r+p$,
so \eqref{fd:errors} and \eqref{fd:correspondence} give
$Q=(a^2,b^2)$. Varying the weight ratio sweeps out
$0<\theta<\pi/2$. At fixed horizontal coordinate $y_1=x$
with $0<x<a^2$, the segment has height
$h_\theta(x)=b^2(1-x/a^2)$. Its derivative
\[
 \partial_\theta h_\theta(x)=\frac{2b(ra+pb)}{a^3}(x-\lambda a^2)
\]
has the sign of $x-\lambda a^2$, where
$\lambda=ra/(ra+pb)=(1-r+p)/2$.
Both $\lambda$ and $a$ increase strictly from zero to one.
For fixed $0<x<1$, the height therefore increases and then
decreases over the angles with $a^2\geq x$. Its unique maximum
occurs at $x=\lambda a^2$, so the segment touches the envelope at
\[
 T=(\lambda a^2,(1-\lambda)b^2).
\]
Since $(\lambda a^2)'>0$ in the interior and
$\partial_\theta h_\theta=0$ at contact, the chain rule gives
the same slope $-b^2/a^2$ for the envelope and the segment.
The limiting endpoints are $(0,1)$ and $(1,0)$. Equal weights
give $\theta=\pi/4$ and $T=Q/2$.

\Needspace{10\baselineskip}
\section{A critical plane and a common eigenline}\label{app:eigenline}

For $(Z\oplus1,X\oplus1)$ fix arbitrary positive weights.
The qubit $K$ is a critical plane with $\Delta_*=1$. By
Theorem~\ref{fd:boundary} the full pair and its restriction to
$K$ have the same $\mathcal A$ and the same two Pareto boundaries.
Write $Q$ for the intercept vector in \eqref{fd:correspondence}.

Keep \eqref{pair:parent} at $\theta_*$ on $K$. To prescribe
errors $x\in[0,4]^2$ on the common eigenline, draw a single
number $u$ uniformly from $(0,1)$. Report $-1$ for $j$ if
$u<\sqrt{x_j}/2$ and $+1$ otherwise. Both targets give $+1$
there, so the residual means are $-\sqrt{x_j}$. The direct sum
of this joint distribution and the qubit measurement gives,
by the block argument of \eqref{fd:directsum},
\[
 Q_j^{\rm ind}(N)=\max\{Q_j,x_j\},\quad
 W_\alpha(N)=\max\{t,\alpha\cdot x\}.
\]
For $x=sQ$ with $0\leq s\leq1$, we have $Q^{\rm ind}(N)=Q$
and $W_\alpha(N)=t\max\{1,2s\}$. This exhausts the interval
$[t,2t]$ allowed by \eqref{eq:fixed-device-bounds} at fixed $Q$.

The eigenline state is maximizing whenever $\alpha\cdot x\geq t$.
Conversely \eqref{eq:supporting-bound} and $q_j^N(\rho)\leq4$
are necessary. Thus
\[
 \mathcal C_\alpha=\{x\in[0,4]^2:\alpha\cdot x\geq t\}.
\]
In particular $(4,4)\in\mathcal C_\alpha\setminus\mathcal C_\alpha^K$,
since error four requires a deterministic target outcome and
$Z,X$ have no common eigenstate.

\makeatletter\let\auto@bib@innerbib\@empty\makeatother

\end{document}